\pdfoutput=1
\documentclass[11pt,letterpaper]{article}
\usepackage[T1]{fontenc}
\usepackage{lmodern,microtype}
\usepackage[margin=0.97in]{geometry}
\usepackage{amsmath,amssymb,amsthm,mathtools}
\usepackage[dvipsnames]{xcolor}
\usepackage{tikz}
\usetikzlibrary{arrows.meta}
\definecolor{qteal}{HTML}{16877E}
\definecolor{qberry}{HTML}{B0305C}
\definecolor{qgold}{HTML}{D9981B}
\definecolor{qink}{HTML}{444444}
\definecolor{qline}{HTML}{B5B5B5}
\definecolor{qghost}{HTML}{DCDCDC}
\tikzset{
  qlab/.style={font=\small,text=qink,align=center},
  qsub/.style={font=\footnotesize,text=qink,align=center},
  qarr/.style={->,line width=0.7pt,draw=qink,>={Stealth[length=2.2mm]}}}
\usepackage[colorlinks=true,linkcolor=MidnightBlue,citecolor=MidnightBlue,urlcolor=MidnightBlue]{hyperref}
\newtheorem{theorem}{Theorem}[section]

\newtheorem{lemma}[theorem]{Lemma}
\newtheorem{fact}[theorem]{Fact}
\theoremstyle{definition}
\newtheorem{definition}[theorem]{Definition}
\newtheorem{remark}[theorem]{Remark}
\newcommand{\E}{\mathbb E}
\newcommand{\F}{\mathbb F_2}
\newcommand{\Tr}{\operatorname{Tr}}
\newcommand{\Id}{\mathrm{Id}}
\newcommand{\ind}[1]{\mathbf 1[#1]}
\newcommand{\norm}[1]{\left\lVert#1\right\rVert}
\newcommand{\ketbra}[1]{|#1\rangle\langle#1|}
\newcommand{\rank}{\operatorname{rank}}
\newcommand{\cA}{\mathcal A}
\newcommand{\cC}{\mathcal C}
\newcommand{\cM}{\mathcal M}
\newcommand{\eps}{\varepsilon}

\newcommand{\Ness}{N_{\mathrm{ess}}}

\hypersetup{pdftitle={Fast Learning Requires Good Memory, Even Quantum Memory: A Tight Time-Space Lower Bound for Parity Learning},pdfauthor={Yassine Hamoudi, Frederic Magniez, Thomas Vidick, Pei Wu}}
\title{Fast Learning Requires Good Memory, Even Quantum Memory: \\A Tight Time-Space Lower Bound for Parity Learning}
\author{%
 \begin{tabular}{c@{\hspace{4em}}c}
  Yassine Hamoudi & Fr\'ed\'eric Magniez\\[1pt]
  {\small Universit\'e de Bordeaux, CNRS, LaBRI} & {\small Universit\'e Paris Cit\'e, CNRS, IRIF}\\
  {\small\texttt{ys.hamoudi@gmail.com}} & {\small\texttt{magniez@irif.fr}}\\[12pt]
  Thomas Vidick & Pei Wu\\[1pt]
  {\small EPFL and Weizmann Institute of Science} & {\small Penn State University}\\
  {\small\texttt{thomas.vidick@epfl.ch}} & {\small\texttt{pkw5226@psu.edu}}
 \end{tabular}}
\date{}
\begin{document}
\maketitle
\vspace{-1.6em}

\begin{abstract}
We study the problem of learning an unknown string $x\in\F^n$ from a stream of classical samples, each a random linear equation $a\cdot x=b$ satisfied by $x$. We prove that a learner whose memory consists of at most $n^2/10$ qubits in total finds $x$ with exponentially small probability, even after observing $2^{cn}$ samples, for a constant $c>0$. Previously, such a quadratic lower bound on the memory was known only for classical memory, by a theorem of Raz (FOCS 2016, JACM 2019), and for classical-quantum hybrid memory with at most $\delta n$ qubits for a small constant $\delta>0$, by a result of Liu, Raz and Zhan (STOC 2023).

Our proof treats classical and quantum memory alike. It compares the learner with a simulated process in which the memory could have been prepared from a hidden system of at most $n/4$ linear equations satisfied by $x$. Before each sample, the simulated process forgets some of the equations and redraws $x$ among the solutions of the rest, in order to make room in the hidden system for the next sample. We show that the joint state of $x$ and the memory remains exponentially close in the two processes. Since in the simulated process the memory depends on $x$ only through the hidden system, and $x$ is uniform over at least $2^{3n/4}$ candidates conditioned on this system, the learner outputs $x$ with exponentially small probability.
\end{abstract}

\section{Introduction}

In the parity learning problem, an unknown string $x\in\F^n$ is chosen uniformly at random and a learner tries to find it from a stream of samples $(a_1,b_1),(a_2,b_2),\ldots$, where each $a_t\in\F^n$ is uniform and independent and $b_t=a_t\cdot x$. Each sample is a linear equation $a_t\cdot x=b_t$ satisfied by $x$, and we call $a_t$ its \emph{mask} and $b_t$ its \emph{label}. The learner receives the samples one at a time, and its memory is the information that it carries over consecutive samples. Gaussian elimination finds $x$ from $O(n)$ samples using $O(n^2)$ bits of memory, while trying all candidates for $x$ takes only $O(n)$ bits of memory and an exponential number of samples. Learning under memory constraints was studied by Shamir~\cite{Sha14} and by Steinhardt, Valiant and Wager~\cite{SVW16}. The latter authors conjectured that any learner requires either $\Omega(n^2)$ bits of memory or an exponential number of samples. Raz~\cite{Raz18} proved the conjecture: every \emph{classical} learner for parity learning that uses fewer than $n^2/25$ bits of memory requires an exponential number of samples.

Many works extended Raz's theorem. Kol, Raz and Tal~\cite{KRT17} proved bounds for sparse parities. Raz~\cite{Raz17}, Moshkovitz and Moshkovitz~\cite{MM17,MM18}, Beame, Oveis Gharan and Yang~\cite{BGY18}, and Garg, Raz and Tal~\cite{GRT18} gave general techniques that apply to large classes of learning problems. Garg, Raz and Tal~\cite{GRT19} and Lyu, Tal, Wu and Yang~\cite{LTWY23} allowed the learner several passes over the stream. All these results concern classical memory. In the quantum setting the samples remain classical, but the learner may keep a quantum memory: upon receiving a sample, it applies an arbitrary quantum channel, called its \emph{update}, to its memory and the sample. Liu, Raz, and Zhan~\cite{LRZ23} proved that any parity learner with a hybrid memory of at most $n^2/1000$ classical bits and $n/1000$ qubits requires $2^{\Omega(n)}$ samples. Their proof technique is inherently limited to the regime in which the quantum memory is smaller than the length $n$ of the unknown parity vector $x$. In particular, it remained open whether a larger quantum memory, say of $2n$ qubits, suffices to learn parity from $2^{o(n)}$ samples. We close this gap by proving that the quadratic lower bound holds for the total memory, regardless of how it is divided between classical bits and qubits.

\begin{theorem}[Main theorem, informal]\label{thm:intro}
There are constants $\kappa,c>0$ such that the following holds for all sufficiently large $n$. Every quantum learner for parity learning on $n$ bits whose memory consists of at most $\kappa n^2$ qubits in total, and which receives at most $2^{cn}$ samples, outputs $x$ with probability at most $2^{-cn}$.
\end{theorem}

We will give the precise statement as Theorem~\ref{thm:main}, which holds for every fixed $\kappa<1/8$, for example $\kappa=1/10$. Since Gaussian elimination needs only $O(n^2)$ bits of memory, the bound on the memory is optimal up to the constant $\kappa$. The bound on the number of samples is optimal up to the constant $c$ in the exponent as well, since exhaustive search, with each candidate for $x$ checked against $O(n)$ fresh samples, takes only $O(n)$ bits of memory and $2^{O(n)}$ samples. Since the number of samples is a lower bound on the running time of the learner, Theorem~\ref{thm:intro} is a time-space lower bound. Our argument gives a new proof of Raz's theorem for classical memory that extends readily to quantum learners. In particular, a quantum learner that uses $2^{o(n)}$ samples needs as much memory as a classical one, up to a constant factor.

\subsection{Related work}

Theorem~\ref{thm:intro} shows that the memory-sample tradeoff of Raz extends to quantum memory: any parity learner requires either $\Omega(n^2)$ qubits of memory or $2^{\Omega(n)}$ samples. In contrast, quantum memory and quantum data are known to yield large advantages in several other settings, which we now review.

\paragraph{Quantum memory for classical data.}
Quantum memory can exponentially reduce the space needed to process a classical data stream. Le Gall~\cite{LG06} gave an early example. For Boolean Hidden Matching, Gavinsky, Kempe, Kerenidis, Raz and de Wolf~\cite{GKKRW08} showed that $O(\log n)$ qubits suffice, whereas every classical algorithm needs $\Omega(\sqrt n)$ bits. Kallaugher~\cite{Kal22} later established a polynomial space advantage for triangle counting in certain parameter regimes. Exponential savings are also known for approximating the values of Max-DICUT~\cite{KPV24} and Max-$k$SAT~\cite{WY26}. For both problems, the quantum algorithms use polylogarithmic space and work for every stream order. The classical lower bounds of $\Omega(\sqrt n)$ bits for the same approximation ratios exploit a worst-case ordering of the stream via reductions from one-way communication complexity~\cite{CGV20}. Bouland, Ding and Jain~\cite{BDJ26} and Voronova~\cite{Vor26} recently proved exponential quantum space advantages for other problems even when the stream arrives in uniformly random order. In a model that allows correlations between successive classical samples, Zhao, Zlokapa, Neven, Babbush, Preskill, McClean and Huang~\cite{ZZNBPMH26} proved exponential quantum space savings for tasks including binary classification and dimensionality reduction.

Quantum memory can also reduce the number of samples needed to learn from i.i.d.\ classical data. Aaronson and Drucker~\cite{AD11} showed how to distinguish arbitrarily close coin biases using a single qubit. For instance, their method needs only $m^2$ independent tosses to decide with bounded error whether a coin lands heads with probability $1/2+1/m$ or $1/2-1/m$. With any fixed number of classical bits, the same task requires at least $2^{m^{\Omega(1)}}$ tosses~\cite{Ste13}.

\paragraph{Quantum memory for quantum data.}
Giving the learner access to quantum samples can be more demanding in practice than providing classical samples, but it allows for a larger class of algorithms. In the quantum example model introduced by Bshouty and Jackson~\cite{BJ95}, the learner receives copies of $\sum_a\sqrt{D(a)}\,|a\rangle|f(a)\rangle$, a coherent superposition of the labeled examples of a function $f$ under a distribution $D$. Bshouty and Jackson showed that DNF formulas can be learned in polynomial time under the uniform distribution in this model, whereas the best known classical algorithms run in quasipolynomial time. For parity learning, the Bernstein--Vazirani algorithm~\cite{BV97} can be used to recover $x$ with probability $1/2$ from a single quantum example $2^{-n/2}\sum_a |a\rangle|a\cdot x\rangle$. In the PAC and agnostic learning models, however, Arunachalam and de Wolf~\cite{AW18} showed that classical and quantum sample complexities agree up to constant factors.

When a learner receives successive copies of an unknown quantum state, carrying quantum information from one copy to the next can also exponentially reduce the sample complexity. For example, Huang, Kueng and Preskill~\cite{HKP21} showed this for estimating all Pauli expectation values, and Chen, Cotler, Huang and Li~\cite{CCHL21} established a similar separation for purity testing. These are only two representative results on the role of quantum memory in learning quantum states. This literature is extensive, and we refer the reader to the survey of Anshu and Arunachalam~\cite{AA24} for a broader account.

\subsection{Proof overview}

\paragraph{Prepared states.}
Imagine drawing at most $k$ linearly independent equations, where $k$ will be a constant fraction of $n$, choosing $x$ uniformly among their solutions, and preparing the memory from the equations alone. We say that the resulting joint state of $x$ and the memory is \emph{prepared from at most $k$ equations}. By data processing, guessing $x$ from the memory is no easier than guessing it from the equations themselves. Since $x$ is uniform on at least $2^{n-k}$ solutions given the equations, the guessing probability is at most $2^{k-n}$, however the memory was prepared. Describing what the learner knows by an affine subspace containing $x$ is the idea of Raz's original proof~\cite{Raz18}, which simulates a general branching program by one whose vertices are labeled by such subspaces. In our proof the equations describe how a state could have been prepared, and not what the memory contains, which is what makes the argument work for quantum memory.

The proof is an induction on the number of samples. We compare the real process of the learner with a \emph{simulated process} whose state at every time step is prepared from at most $k$ equations. We refer to these equations as the \emph{hidden system}. The induction hypothesis is that after $t$ samples the two joint states of $x$ and the memory are close in trace distance, and the induction step bounds how much the distance grows with one more sample.

\paragraph{Forgetting.}
A sample $(a,b)$ adds an equation to the hidden system. The hidden system has rank at most $k$, and we call a system of rank $k$ \emph{full}. When the hidden system is full, the simulated process first forgets some of its equations to make room. It replaces the hidden system $G$ by a subsystem $J$ of smaller rank, whose equations may be linear combinations of those of $G$, and it draws a new string $x'$ uniformly among the solutions of $J$, which replaces $x$. It may also replace the memory by an arbitrary state, called the \emph{stand-in} state, and we will exploit this freedom below. The way $J$ and the stand-in state are chosen is the \emph{forgetting rule}. Then the simulated process draws the sample itself, in the same way as the learner's samples are drawn: a fresh uniform mask $a$, independent of everything so far, labeled by $x'$, so that the sample is $u=(a,a\cdot x')$. It then applies the learner's update to the memory and $u$, and the new hidden system is $J+\langle u\rangle$. Since the sample is drawn after forgetting, its label $b' = a\cdot x'$ is computed from $x'$, and the new state is again prepared from at most $k$ equations, namely from $J+\langle u\rangle$.

Note that, unlike the real process, the simulated process does not keep $x$ fixed. This is not an issue, since the success probability of the learner depends only on the joint state of $x$ and the memory, and this joint state is the only quantity that we compare between the two processes. The goal is to show that for some forgetting rule, forgetting changes this joint state only slightly in trace distance.

\paragraph{An example.}
Let $k=2$, let the hidden system consist of the two equations $x_1=b_1$ and $x_2=b_2$, and suppose that the memory holds the single bit $w=b_1+b_2$, as for a learner that saw the two samples and kept the parity of their labels. The bits $b_1$ and $b_2$ are independent and uniform when $x$ is uniformly random, so neither equation alone carries any information about $w$. Keeping one of the two equations, say $x_1=b_1$, together with the memory does not work: the original $x$ satisfies $x_1+x_2=w$ with certainty, whereas the redrawn string $x'$ would satisfy it only with probability $1/2$. Instead, we keep the sum of the two equations, namely $x_1+x_2=w$, and draw $x'$ uniformly among its solutions. Given $w=1$, the first two bits of $x'$ are $01$ or $10$ with equal probability, and so are those of the original $x$, because the labels $(b_1,b_2)$ are $(0,1)$ or $(1,0)$ with equal probability. The other bits are uniform in both cases. So the joint state of $x$ and the memory does not change at all, although for fixed labels the distribution of $x$ changes by total variation distance $1/2$. This is consistent with our goal, since the hidden system is not part of the joint state that we compare. The example also shows that the equations to keep need not be among the original equations. They are the linear combinations that the memory knows.

\paragraph{Essential systems.}
The cost of forgetting is the distance between the joint states of $x$ and the memory in the simulated process before and after forgetting. To bound it, imagine a \emph{distinguisher} that sees $x$ and the memory and tries to tell whether forgetting took place, as the check $x_1+x_2=w$ did in the example. Its \emph{advantage} is the difference between the probabilities with which it accepts the state before and after forgetting, and the maximum advantage over all distinguishers equals the trace distance between the two states. By the minimax theorem it suffices to defeat each strategy of the distinguisher, which we call a \emph{test}, with a forgetting rule chosen after seeing it.

Fix a test, and for a system $J$ let $q_J$ be the best acceptance probability over states of the memory when $x$ is uniform on the solutions of $J$. On a hidden system $G$, the test accepts the state before forgetting with probability at most $q_G$. If the forgetting rule keeps a subsystem $J$ and uses as its stand-in state a state of the memory that attains $q_J$, then the test accepts the state after forgetting with probability $q_J$. Hence, on $G$, the acceptance probability decreases by at most $q_G-q_J$. We call a full system $G$ \emph{essential} for the test if the test needs all the equations of $G$, in the sense that $q_G-q_J>\eps$ for every proper subsystem $J$ of $G$, where $\eps=2^{-\Theta(n)}$ is a small parameter. On a full system that is not essential, some subsystem $J$ decreases the acceptance probability by at most $\eps$. Therefore, against this test, forgetting costs at most $\eps$ plus the probability that the hidden system is essential.

The second term of this cost bound, namely the probability that the hidden system is essential, is unavoidable in general. Indeed, consider the test that ignores the memory and accepts if and only if $x$ solves a fixed full system $G_*$. For this test $q_{G_*}=1$, whereas $q_J\le1/2$ for every proper subsystem $J$ of $G_*$, since $J$ has at least twice as many solutions as $G_*$. Hence $G_*$ is essential, and if the hidden system were equal to $G_*$ with probability one, then every forgetting rule would incur a cost of at least $1/2$. In general, by a union bound, the second term is at most the number of essential systems times the maximum probability that the simulated process reaches a fixed full system. We bound these two quantities in turn.

\paragraph{Counting essential systems.}
Our main lemma, Lemma~\ref{lem:count}, says that for every test at most $2^{\kappa n^2+k^2/2+O(k)}\eps^{-2k}$ full systems are essential. This is the only place in the proof where the size of the memory is used: it enters through the factor $2^{\kappa n^2}$, the dimension of the memory. We sketch the argument for classical memory, where this dimension is the number of memory states. Each essential system $G$ has a best memory state, namely one at which the test accepts with probability $q_G$. Hence it suffices to fix a memory state and show that it is the best one for fewer than $2^{k^2/2+O(k)}\eps^{-2k}$ essential systems. We will show that some equation is common to many of these systems, that some second equation is common to many of those, and so on, in such a way that after $k$ such steps more than an $\eps^{2k}2^{-k^2/2-O(k)}$ fraction of the systems remain. By construction, the remaining systems have $k$ independent equations in common and therefore coincide, since a full system is determined by $k$ independent equations. It follows that there were fewer than $2^{k^2/2+O(k)}\eps^{-2k}$ such systems initially. The argument for quantum memory is similar. The joint state seen by the distinguisher is now a classical--quantum state, and the dimension of the memory plays the role of the number of memory states.

\paragraph{Reaching a fixed system.}
It remains to show that the simulated process puts little probability on any fixed full system regardless of the forgetting rule.
The hidden system receives one fresh uniform mask per sample, and the forgetting rule chooses the kept system $J$ before that mask is drawn. To reach a fixed system $G_*$ at time $t$, the process must collect the $k$-dimensional space of masks of $G_*$ one dimension at a time. If the masks of $J$ intersect this space in a subspace of dimension $i-1$, then a fresh mask increases this dimension only if it lies in the span of the masks of $J$ and $G_*$ together, since any mask of $G_*$ that it adds to the system is the sum of the fresh mask and a mask of $J$. This span has at most $2^{k-1}\cdot2^k/2^{i-1}=2^{2k-i}$ vectors, so the dimension increases from $i-1$ to $i$ with probability at most $2^{2k-i-n}$. Taking the product over $i=1,\ldots,k$, and a union bound over the $\binom{t}{k}\le t^k$ choices of the steps at which the dimension increases to $1,\ldots,k$ for the last time, the simulated process holds $G_*$ at time $t$ with probability at most $t^k\,2^{-k(n-3k/2)+O(k)}$.

\paragraph{Putting things together.}
By the last three paragraphs, each step costs at most $\eps$ plus the number of essential systems times this probability, which is at most $\eps+2^{\kappa n^2-k(n-2k)+O(k)}\eps^{-2k}t^k$. For $k=n/4$ the exponent $k(n-2k)$ is $n^2/8$. The factors $\eps^{-2k}$ and $t^k$ are $2^{O(cn^2)}$ for $\eps=2^{-3cn}$ and $t\le2^{cn}$, so every $\kappa<1/8$ works when $c$ is small enough, for example $\kappa=1/10$. Over $2^{cn}$ steps the $\eps$ terms add up to at most $2^{-2cn}$, so the two processes stay exponentially close, and the learner guesses $x$ with probability at most $2^{k-n}$ plus their distance.

\paragraph{Organization.}
After the preliminaries in Section~\ref{sec:prelim} and the model in Section~\ref{sec:model}, Section~\ref{sec:proof} proves the main theorem, Theorem~\ref{thm:main}, from two lemmas: Lemma~\ref{lem:forget}, which bounds the cost of forgetting, and Lemma~\ref{lem:reach}, which bounds the probability that the simulated process reaches a fixed system. Section~\ref{sec:minimax} uses the minimax theorem to reduce Lemma~\ref{lem:forget} to the counting bound for essential systems, Lemma~\ref{lem:count}, which we prove in Section~\ref{sec:essential}. Finally, Section~\ref{sec:reach} proves Lemma~\ref{lem:reach}.

\section{Preliminaries}\label{sec:prelim}

This section fixes notation and introduces systems of linear equations, which we use to describe how the joint state of $x$ and the memory could have been prepared.

\subsection{Notation}

We equip $\F^n$ with the usual dot product. All logarithms are binary. We write $\ind{\cdot}$ for the indicator of an event, $\norm{A}$ for the operator norm, which for $A\succeq0$ is the largest eigenvalue, $\norm{A}_1=\Tr|A|$ for the trace norm, $\preceq$ for the positive semidefinite order and $\Id$ for the identity.

A \emph{state} is a positive semidefinite matrix of trace one, and a \emph{channel} is a linear map on matrices of the form $\rho\mapsto\sum_iK_i\rho K_i^\dagger$ with $\sum_iK_i^\dagger K_i=\Id$, where the matrices $K_i$ need not be square, so a channel may change the dimension. These are exactly the completely positive trace-preserving maps. A \emph{measurement} with outcomes $y$ is a family of matrices $0\preceq \cM_y\preceq\Id$ that sum to the identity, and on the state $\rho$ it gives the outcome $y$ with probability $\Tr(\cM_y\rho)$. For classical memory the learner's states are diagonal, and the reader may read them as probability distributions on the classical memory states, channels as randomized functions, and trace norms as $\ell_1$ norms.

We write the joint state of $x$ and the memory, which is the classical--quantum state $\sum_x\ketbra{x}\otimes\rho_x$, as a family of blocks $\{\rho_x\}_{x\in \F^n}$, where $\rho_x$ is positive semidefinite and $\Tr\rho_x$ is the probability of $x$, so that $\sum_x\Tr\rho_x=1$. We measure the distance between two such states by $\sum_x\norm{\rho_x-\rho'_x}_1$, which is twice their trace distance. A channel applied to the memory does not increase the trace norm of a Hermitian matrix.

\subsection{Systems of linear equations}\label{sec:systems}

\begin{definition}[Systems of equations]\label{def:system}
We write the equation $a\cdot x=b$ as $(a,b)\in\F^n\times\F$, and call $a$ its \emph{mask} and $b$ its \emph{label}. A \emph{system} $J$ is the span of some equations whose masks are linearly independent. Its \emph{rank} is the number of these equations, which is also its dimension, and its solutions form the affine subspace
\[
 F_J=\{x\in \F^n:a\cdot x=b\text{ for every }(a,b)\in J\}.
\]
We write $\mu_J$ for the uniform distribution on $F_J$, so that $\mu_J(x)=2^{\rank J-n}\,\ind{x\in F_J}$.
\end{definition}

For a system $J$ of rank $j$, $F_J$ has dimension $n-j$. The masks of $J$ form a subspace $\bar J$ of $\F^n$, also of dimension $j$. For every $a\in\bar J$ there is a unique $b$ such that $(a,b)\in J$, which we call the \emph{label of $a$ in $J$}. A \emph{subsystem} of $J'$ is a system $J\subseteq J'$, that is, any linear subspace of $J'$. It may contain sums of equations of $J'$, as in the example of the introduction. The \emph{empty system} $\varnothing$, spanned by no equations, has rank zero and $F_\varnothing=\F^n$. If $u=(a,b)$ is an equation consistent with $J$, that is, an equation satisfied by some $x\in F_J$, then $J+\langle u\rangle$ is the system spanned by $J$ and $u$. Its rank is one more than that of $J$ if $a\notin\bar J$, and it equals $J$ otherwise. We write $K\gtrdot J$, or equivalently $J\lessdot K$, and call $K$ an \emph{extension} of $J$, if $J\subseteq K$ and the rank of $K$ is one greater than the rank of $J$. If $J\subseteq G$ have ranks $j$ and $k$, then $G$ contains exactly $2^{k-j}-1$ extensions of $J$, one for each nonzero element of the quotient $G/J$. Finally, for a family of operators $\{U_x\}$ indexed by $x\in \F^n$ we write
\[
 U_J=\E_{x\sim\mu_J}U_x .
\]

Passing from $J$ to an extension halves the set of solutions. The following fact, which is Parseval's identity on $F_J$, records how the averages $U_J$ change.

\begin{fact}[Parseval's identity on an affine subspace]\label{fact:parseval}
Let $J$ be a system of rank $j<n$ and let $\{U_x\}$ be Hermitian operators. For $K\gtrdot J$ let $D_K=U_K-U_J$.
\begin{enumerate}
 \setlength{\itemsep}{2pt}
 \item For every system $G\supseteq J$,
 \begin{equation}\label{eq:telescope}
  U_G-U_J=\sum_{J\lessdot K\subseteq G}D_K .
 \end{equation}
 \item If $0\preceq U_x\preceq\Id$ for every $x$, then
 \begin{equation}\label{eq:half}
  \sum_{K\gtrdot J}D_K^2=2\Big(\E_{x\sim\mu_J}U_x^2-U_J^2\Big)\preceq\tfrac12\,\Id .
 \end{equation}
\end{enumerate}
\end{fact}

\begin{proof}
For $a\in \F^n$ let $H_a=\E_{x\sim\mu_J}(-1)^{a\cdot x}U_x$. If $a'\in\bar J$, then $a'\cdot x$ is the same for all $x\in F_J$, namely the label of $a'$ in $J$, so $H_{a+a'}=\pm H_a$. Let $u=(a,b)$ with $a\notin\bar J$. Exactly half of the points of $F_J$ satisfy $a\cdot x=b$, and $\tfrac12\big(1+(-1)^{a\cdot x+b}\big)$ is the indicator of this half, so
\begin{equation}\label{eq:halves}
 U_{J+\langle u\rangle}=\E_{x\sim\mu_J}\big(1+(-1)^{a\cdot x+b}\big)U_x=U_J+(-1)^bH_a .
\end{equation}

\emph{First item.} Let $\mathcal B$ be a set of equations that extends a basis of $J$ to a basis of $G$. As in~\eqref{eq:halves},
\[
 U_G=\E_{x\sim\mu_J}\prod_{(a,b)\in\mathcal B}\big(1+(-1)^{a\cdot x+b}\big)U_x
 =\sum_{(a,b)\in\operatorname{span}\mathcal B}(-1)^b\,H_a .
\]
The term $(a,b)=(0,0)$ is $U_J$. Every other term has $a\notin\bar J$, and by~\eqref{eq:halves} it equals $U_K-U_J$ for $K=J+\langle(a,b)\rangle$. As $(a,b)$ ranges over the nonzero elements of $\operatorname{span}\mathcal B$, the system $K$ ranges over the extensions of $J$ inside $G$, each exactly once.

\emph{Second item.} Choose one representative $s$ for each coset of $\F^n/\bar J$, with $s=0$ for the zero coset. The $2^{n-j}$ functions $x\mapsto(-1)^{s\cdot x}$ on $F_J$ are orthonormal for $\mu_J$, because the product of two distinct ones has mean zero, and their number is $|F_J|$. So they form an orthonormal basis of the functions on $F_J$. Expanding each matrix entry of $U_x$, as a function of $x$, in this basis gives the matrix identity $U_x=\sum_s(-1)^{s\cdot x}H_s$ for $x\in F_J$, because the coefficient of $(-1)^{s\cdot x}$ is $\E_{x\sim\mu_J}(-1)^{s\cdot x}U_x=H_s$. Therefore
\[
\begin{aligned}
 \E_{x\sim\mu_J}U_x^2
 &=\E_{x\sim\mu_J}\Big(\sum_s(-1)^{s\cdot x}H_s\Big)\Big(\sum_{s'}(-1)^{s'\cdot x}H_{s'}\Big)\\
 &=\sum_{s,s'}\Big(\E_{x\sim\mu_J}(-1)^{(s+s')\cdot x}\Big)H_sH_{s'}\\
 &=\sum_sH_s^2 .
\end{aligned}
\]
The first line substitutes the expansion into both factors of the matrix product $U_x^2=U_xU_x$. The second line multiplies out and moves the average inside the sum, which is possible because the signs are scalars. The third line uses orthonormality: $\E_{x\sim\mu_J}(-1)^{(s+s')\cdot x}$ equals one if $s=s'$ and zero otherwise. Since $H_0=U_J$, the term with $s=0$ is $U_J^2$. Each nonzero coset gives exactly two extensions of $J$, one for each label, and $D_K^2=H_s^2$ for both of them by~\eqref{eq:halves}. Hence $\sum_{K\gtrdot J}D_K^2=2\sum_{s\ne0}H_s^2=2\big(\E_{x\sim\mu_J}U_x^2-U_J^2\big)$, which is the identity in~\eqref{eq:half}. If $0\preceq U_x\preceq\Id$, then $U_x^2\preceq U_x$, so $\E_{x\sim\mu_J}U_x^2-U_J^2\preceq U_J-U_J^2\preceq\frac14\,\Id$.
\end{proof}

\section{The model and the main theorem}\label{sec:model}

We now define the model. The learner may process each sample arbitrarily, and we bound only the dimension of the memory that it keeps between samples.

Let $x$ be uniform in $\F^n$. At time zero the state is $\rho_x^{(0)}=2^{-n}\rho^{(0)}$, where $\rho^{(0)}$ is a state of the memory independent of $x$ and the samples. At each step $t=1,\ldots,T$ the learner
\begin{enumerate}
 \item[(i)] receives a fresh classical sample $u=(a,a\cdot x)$, with $a$ uniform in $\F^n$, including zero,
 \item[(ii)] applies an arbitrary channel $\Phi^{(t)}$, its \emph{update}, to its memory and the sample.
\end{enumerate}
The masks are independent of one another and of $x$. For an equation $u$ let $\Phi^{(t)}_u=\Phi^{(t)}(\,\cdot\otimes\ketbra{u})$ be the channel that the learner applies to its memory on the sample $u$, and let $\cA_t$ be the linear map on families of operators given by
\begin{equation}\label{eq:step}
 (\cA_t\rho)_x=\E_{a\in \F^n}\,\Phi^{(t)}_{(a,a\cdot x)}(\rho_x).
\end{equation}
Then $\rho^{(t)}=\cA_t\rho^{(t-1)}$, and $\cA_t$ does not increase $\sum_x\norm{\cdot}_1$, because each $\Phi^{(t)}_u$ does not increase the trace norm, by the data processing inequality. The update may depend arbitrarily on the sample. Computation within a step is unrestricted, and so is any workspace discarded by the end of the step.

The memory is everything the learner keeps from one step to the next, classical or quantum, and $S$ is an upper bound on its dimension at every step. Each bit and each qubit doubles the dimension. At time $T$ the learner applies an arbitrary measurement $\{\cM_x\}_{x\in \F^n}$, and its success probability is
\[
 p_{\rm succ}=\sum_x\Tr(\cM_x\rho_x^{(T)}).
\]
We may assume without loss of generality that the learner outputs its guess at time $T$. Indeed, a learner that stops earlier can store its guess in a separate space of dimension $2^n$ on which the later updates act trivially. This increases the dimension of the memory to at most $S+2^n$, which changes $\kappa$ by $o(1)$.

\begin{theorem}[Main theorem]\label{thm:main}
For every fixed $0\le\kappa<1/8$ there is $c>0$ such that, for all sufficiently large $n$, every learner as above whose memory has dimension $S\le2^{\kappa n^2}$, and which receives $T\le 2^{cn}$ samples, has success probability
\[
 p_{\rm succ}\le 2^{-cn}.
\]
For example, $\kappa=1/10$ and $c=1/100$ suffice.
\end{theorem}

\section{The simulation argument}\label{sec:proof}

In this section we prove Theorem~\ref{thm:main} from two lemmas, which we prove in Sections~\ref{sec:minimax}--\ref{sec:reach}. The proof compares the learner with a simulated process whose state is prepared from at most $k$ equations at every step.

Fix $1\le k<n$. We will take $k=\Theta(n)$. A system is \emph{full} if its rank is $k$.

\subsection{Prepared states}

We first make precise what it means for the joint state of $x$ and the memory to be explained by at most $k$ linear equations. The definition describes how the state could have been produced, so it applies to quantum memory as well.

\begin{definition}[Prepared states]\label{def:prep}
A state $\{\rho_x\}$ is \emph{prepared from at most $k$ equations} if there are a probability distribution $\nu$ on systems of rank at most $k$ and, for each system $G$ in its support, a state $\tau_G$ of the memory such that
\begin{equation}\label{eq:prep}
 \rho_x=\E_{G\sim\nu}\,\mu_G(x)\,\tau_G\qquad\text{for every }x .
\end{equation}
\end{definition}

Read as a sampling procedure, \eqref{eq:prep} chooses a system $G$ from $\nu$, prepares the memory in the state $\tau_G$, and chooses $x$ uniformly in $F_G$. The memory and $x$ are independent given $G$. The distribution $\nu$ may be far from uniform. As in Raz's proof~\cite{Raz18}, given $G$, $x$ is uniform on an affine subspace. The difference is that $G$ describes how the state was prepared, not what the memory contains. We record two properties of prepared states.

\begin{fact}[Properties of prepared states]\label{fact:prep}
\begin{enumerate}
 \setlength{\itemsep}{2pt}
 \item \emph{Guessing.} If $\{\rho_x\}$ is prepared from at most $k$ equations, then every measurement $\{\cM_x\}$ satisfies $\sum_x\Tr(\cM_x\rho_x)\le2^{k-n}$.
 \item \emph{Update.} If $\{\rho_x\}$ is prepared from at most $k-1$ equations with distribution $\nu$ and states $\tau_G$, then $\cA_t\rho$ is prepared from at most $k$ equations with distribution $\nu'$ and states $\tau'_{G'}$, where $\nu'$ is the distribution of $J+\langle u\rangle$ for $J\sim\nu$ and the following random equation $u=(a,b)$. The mask $a$ is uniform in $\F^n$ and independent of $J$. If $a\notin\bar J$, the label $b$ is a uniform bit, and otherwise $b$ is the label of $a$ in $J$.
\end{enumerate}
\end{fact}

\begin{proof}
For the first item, let $\rho=\sum_x\rho_x=\E_{G\sim\nu}\tau_G$. Since $\mu_G(x)\le2^{\rank G-n}\le2^{k-n}$, we have $\rho_x\preceq2^{k-n}\rho$, and therefore $\sum_x\Tr(\cM_x\rho_x)\le2^{k-n}\sum_x\Tr(\cM_x\rho)=2^{k-n}$, because $\sum_x\cM_x=\Id$ and $\Tr\rho=1$.

For the second item, fix $J$ and $a$. If $a\notin\bar J$, half of $F_J$ satisfies $a\cdot x=0$ and half satisfies $a\cdot x=1$, so $\mu_J(x)=\tfrac12\sum_b\mu_{J+\langle(a,b)\rangle}(x)$, and on $F_{J+\langle(a,b)\rangle}$ the sample is $(a,b)$. If $a\in\bar J$, the sample is $(a,b)$ with $b$ the label of $a$ in $J$ for every $x\in F_J$, and $J+\langle(a,b)\rangle=J$. In both cases, with $J$ and $u$ drawn as in the statement,
\[
 (\cA_t\rho)_x=\E\,\mu_{J+\langle u\rangle}(x)\,\Phi^{(t)}_u(\tau_J),
\]
where the expectation is over $J$ and $u$. Grouping the terms by the system $G'=J+\langle u\rangle$, whose rank is at most $k$, gives~\eqref{eq:prep} with $\nu'(G')$ the probability of $G'$ and $\tau'_{G'}$ the conditional expectation of $\Phi^{(t)}_u(\tau_J)$ given $G'$.
\end{proof}

The second item uses that the sample is labeled by the $x$ of the prepared state. The new equation is always consistent with the hidden system, and the update reads only the memory and the sample, so the new memory is again prepared from the new hidden system.

\subsection{Forgetting rules}

Each sample adds an equation to the hidden system, so the simulated process must remove equations before each sample to keep at most $k$ of them. This subsection defines this forgetting step and bounds its cost.

\begin{definition}[Forgetting rules]\label{def:forget}
Let $\{\rho_x\}$ be prepared from at most $k$ equations with distribution $\nu$ and states $\tau_G$. On each full system $G$ in the support of $\nu$, a \emph{forgetting rule} chooses a proper subsystem $J\subsetneq G$ together with a stand-in state of the memory. We record the choice by positive semidefinite operators $\sigma_{G,J}$ on the memory, where $\Tr\sigma_{G,J}$ is the probability of choosing $J$ and $\sigma_{G,J}/\Tr\sigma_{G,J}$ is the stand-in state, so that $\sum_J\Tr\sigma_{G,J}=1$. The \emph{forgotten state} is
\begin{equation}\label{eq:forgotten}
 \widehat\rho_x=\E_{G\sim\nu}\Big(\ind{\rank G<k}\,\mu_G(x)\,\tau_G+\ind{\rank G=k}\sum_{J\subsetneq G}\mu_J(x)\,\sigma_{G,J}\Big).
\end{equation}
\end{definition}

Read as a sampling procedure, forgetting keeps a system of rank less than $k$ and its memory as they are. On a full system $G$ it replaces $G$ and the memory by the chosen $J$ and stand-in state, and it redraws $x$ uniformly in $F_J$. The forgotten state is prepared from at most $k-1$ equations, and its distribution on systems is that of the subsystem kept. Forgetting cannot be free in general. If $\nu$ is the point mass at a full system $G_*$, $x$ solves $G_*$ with probability one before forgetting and with probability at most $1/2$ afterwards. The cost of forgetting is controlled by the largest probability of a full system,
\[
 p_k(\nu)=\max_{\rank G=k}\nu(G).
\]

\begin{lemma}[Forgetting]\label{lem:forget}
Let $0<\eps<1$, and let $\{\rho_x\}$ be prepared from at most $k$ equations with distribution $\nu$ and states $\tau_G$, on a memory of dimension at most $S$. There is a forgetting rule such that
\begin{equation}\label{eq:forget}
 \sum_x\norm{\rho_x-\widehat\rho_x}_1\le2\big(\eps+\Ness\,p_k(\nu)\big),\qquad
 \Ness=S\eps^{-2k}2^{\binom{k+1}{2}} .
\end{equation}
\end{lemma}

Here $\Ness$ is our upper bound on the number of \emph{essential} systems of a test, the notion sketched in the proof overview, so that $\Ness\,p_k(\nu)$ bounds the probability that the hidden system is essential. We will define essential systems in Definition~\ref{def:essential} and prove the bound in Lemma~\ref{lem:count}. The parameter $\eps$ is not a constant. We will take it exponentially small, $\eps=2^{-\Theta(n)}$, so that the error $\eps$ paid at each step stays small over $2^{\Theta(n)}$ steps. Then $\Ness=S\,2^{\Theta(n^2)}$, and~\eqref{eq:forget} is useful only if every full system has probability much less than $1/\Ness$, which is $2^{-\Theta(n^2)}$.

We will prove Lemma~\ref{lem:forget} in Sections~\ref{sec:minimax} and~\ref{sec:essential}. The proof first handles one way of telling $\rho$ from $\widehat\rho$ at a time, and then combines them by the minimax theorem.

\subsection{The simulated process}

The simulated process is a sequence of states $\widetilde\rho^{(t)}$, each prepared from at most $k$ equations with a distribution $\nu_t$ and states $\tau^{(t)}_G$. At time zero, $\widetilde\rho^{(0)}=\rho^{(0)}$ is prepared by the empty system, with $\nu_0$ the point mass at $\varnothing$ and $\tau^{(0)}_\varnothing=\rho^{(0)}$. For $t\ge1$, let $\widehat\rho^{(t-1)}$ be the forgotten state of $\widetilde\rho^{(t-1)}$ under the forgetting rule of Lemma~\ref{lem:forget}, and let
\[
 \widetilde\rho^{(t)}=\cA_t\,\widehat\rho^{(t-1)},
\]
prepared as in Fact~\ref{fact:prep}. As a sampling procedure, one step draws the hidden system $G\sim\nu_{t-1}$, forgets it down to a subsystem $J$ together with a stand-in state of the memory if it is full, and draws a new string $x'$ uniformly in $F_J$. It then draws a fresh uniform mask $a$, independent of everything else, forms the sample $u=(a,a\cdot x')$, applies the learner's update to the stand-in state and $u$, and takes $J+\langle u\rangle$ as the new hidden system.

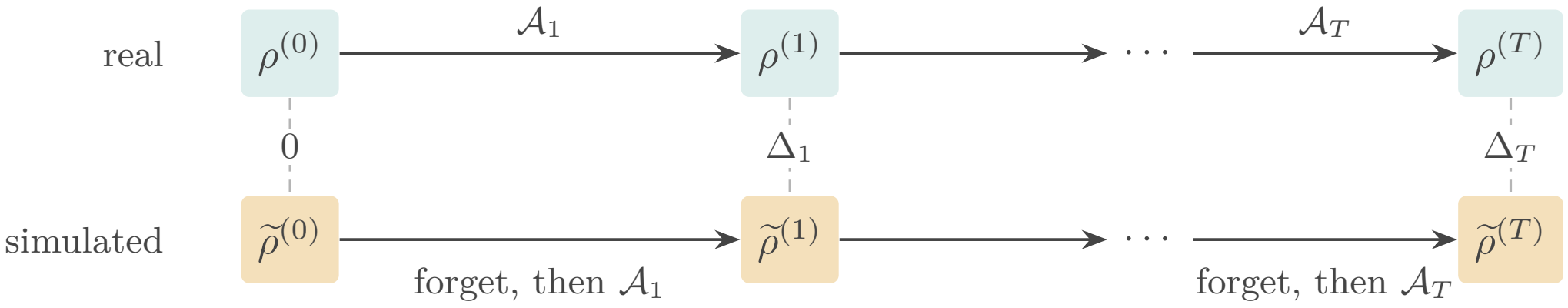
\begin{figure}[ht]
\centering
\begin{tikzpicture}[
  st/.style={rounded corners=2pt,fill=qteal!14,text=qink,inner sep=4pt,minimum height=0.75cm,font=\small},
  sm/.style={rounded corners=2pt,fill=qgold!30,text=qink,inner sep=4pt,minimum height=0.75cm,font=\small},
  gap/.style={draw=qline,line width=0.6pt,densely dashed}]
 \node[st] (R0) at (0,1.6) {$\rho^{(0)}$};
 \node[st] (R1) at (4.3,1.6) {$\rho^{(1)}$};
 \node[qlab] (Rd) at (7.4,1.6) {$\cdots$};
 \node[st] (RT) at (10.5,1.6) {$\rho^{(T)}$};
 \node[sm] (S0) at (0,0) {$\widetilde\rho^{(0)}$};
 \node[sm] (S1) at (4.3,0) {$\widetilde\rho^{(1)}$};
 \node[qlab] (Sd) at (7.4,0) {$\cdots$};
 \node[sm] (ST) at (10.5,0) {$\widetilde\rho^{(T)}$};
 \draw[qarr] (R0) -- node[qsub,above]{$\cA_1$} (R1);
 \draw[qarr] (R1) -- (Rd);
 \draw[qarr] (Rd) -- node[qsub,above]{$\cA_T$} (RT);
 \draw[qarr] (S0) -- node[qsub,below=3pt]{forget, then $\cA_1$} (S1);
 \draw[qarr] (S1) -- (Sd);
 \draw[qarr] (Sd) -- node[qsub,below=3pt]{forget, then $\cA_T$} (ST);
 \draw[gap] (R0) -- node[qsub,fill=white,inner sep=1.5pt]{$0$} (S0);
 \draw[gap] (R1) -- node[qsub,fill=white,inner sep=1.5pt]{$\Delta_1$} (S1);
 \draw[gap] (RT) -- node[qsub,fill=white,inner sep=1.5pt]{$\Delta_T$} (ST);
 \node[qsub,anchor=east] at (-0.95,1.6) {real};
 \node[qsub,anchor=east] at (-0.95,0) {simulated};
\end{tikzpicture}
\caption{The real and the simulated process. Before each update the simulated process forgets part of its hidden system and redraws $x$. A dashed line is the distance $\Delta_t$ between the two joint states of $x$ and the memory, which grows by at most $2(\eps+\Ness\,p_k(\nu_{t-1}))$ at step $t$.}\label{fig:timeline}
\end{figure}

In the real process $x$ is fixed for all $T$ steps, while the simulated process redraws it at every step. This is no obstacle, since we compare only the joint states of $x$ and the memory at each time, as in Figure~\ref{fig:timeline}. Appending a fresh sample and applying the update is the same linear map $\cA_t$ in both processes, so the only additional error at each step is the cost of forgetting.

By Lemma~\ref{lem:forget}, forgetting at step $t$ costs at most $2(\eps+\Ness\,p_k(\nu_{t-1}))$, so we need $p_k(\nu_t)$ to be much smaller than $1/\Ness$ at every step. The forgetting rule may depend on the whole history, but it decides what to keep before the next mask is drawn, and this is all that our second lemma uses. The lemma bounds the probability that the hidden system contains a prescribed subspace of masks, and in particular $p_k(\nu_t)$. For our choice of parameters, this makes $\Ness\,p_k(\nu_t)$ exponentially small in $n^2$. We will prove it in Section~\ref{sec:reach}.

\begin{lemma}[Reaching a fixed system]\label{lem:reach}
Run the simulated process with arbitrary forgetting rules. For every $t\ge0$, every $0\le j\le k$ and every subspace $M\subseteq \F^n$ of dimension $j$,
\begin{equation}\label{eq:reach}
 \Pr_{G\sim\nu_t}\big[M\subseteq\bar G\big]\le \binom tj\,2^{j(k-1-n)+\binom{j+1}{2}} .
\end{equation}
In particular $p_k(\nu_t)\le\binom tk\,2^{k(k-1-n)+\binom{k+1}2}$.
\end{lemma}

\subsection{Proof of Theorem~\ref{thm:main}}\label{sec:mainproof}

\begin{proof}[Proof of Theorem~\ref{thm:main}]
Let $\Delta_t=\sum_x\norm{\rho_x^{(t)}-\widetilde\rho_x^{(t)}}_1$ be the distance between the two processes after $t$ samples. Both processes start at $\rho^{(0)}$, so $\Delta_0=0$. Fix $t\ge1$. The real state is $\rho^{(t)}=\cA_t\rho^{(t-1)}$, and the simulated state is $\widetilde\rho^{(t)}=\cA_t\widehat\rho^{(t-1)}$, where $\widehat\rho^{(t-1)}$ is the forgotten state of $\widetilde\rho^{(t-1)}$. Hence
\[
\begin{aligned}
 \Delta_t
 &=\sum_x\big\|\big(\cA_t\rho^{(t-1)}-\cA_t\widehat\rho^{(t-1)}\big)_x\big\|_1\\
 &\le\sum_x\big\|\rho_x^{(t-1)}-\widehat\rho_x^{(t-1)}\big\|_1\\
 &\le\sum_x\big\|\rho_x^{(t-1)}-\widetilde\rho_x^{(t-1)}\big\|_1+\sum_x\big\|\widetilde\rho_x^{(t-1)}-\widehat\rho_x^{(t-1)}\big\|_1\\
 &\le\Delta_{t-1}+2\big(\eps+\Ness\,p_k(\nu_{t-1})\big).
\end{aligned}
\]
The first inequality is the data processing inequality: $\cA_t$ applies a channel to each block, so it does not increase $\sum_x\norm{\cdot}_1$. For the second, we apply the triangle inequality to each block, passing through the simulated state $\widetilde\rho^{(t-1)}$ before forgetting. This splits the distance at time $t$ into the distance $\Delta_{t-1}$ between the two processes at time $t-1$ and the cost of forgetting at step $t$. Since $\widetilde\rho^{(t-1)}$ is prepared from at most $k$ equations with distribution $\nu_{t-1}$, Lemma~\ref{lem:forget} bounds this cost by $2(\eps+\Ness\,p_k(\nu_{t-1}))$, which gives the last line. Summing over $t=1,\ldots,T$ gives
\[
 \Delta_T\le2T\eps+2\Ness\sum_{t=0}^{T-1}p_k(\nu_t).
\]

To bound the success probability, we split it according to the simulated state:
\begin{equation}\label{eq:final}
\begin{aligned}
 p_{\rm succ}
 &=\sum_x\Tr\big(\cM_x\widetilde\rho_x^{(T)}\big)+\sum_x\Tr\big(\cM_x(\rho_x^{(T)}-\widetilde\rho_x^{(T)})\big)\\
 &\le2^{k-n}+\tfrac12\Delta_T\\
 &\le2^{k-n}+T\eps+\Ness\sum_{t=0}^{T-1}p_k(\nu_t)\\
 &\le2^{k-n}+T\eps+S\binom T{k+1}\eps^{-2k}2^{-k(n-2k)}.
\end{aligned}
\end{equation}
The first inequality bounds the two sums separately. The first sum is at most $2^{k-n}$ by Fact~\ref{fact:prep}, because $\widetilde\rho^{(T)}$ is prepared from at most $k$ equations, and the second is at most $\frac12\Delta_T$, because $0\preceq\cM_x\preceq\Id$ and the traces of the blocks of $\rho^{(T)}-\widetilde\rho^{(T)}$ sum to zero. The second inequality is the bound on $\Delta_T$ above. The last inequality uses Lemma~\ref{lem:reach}, which gives $p_k(\nu_t)\le\binom tk2^{k(k-1-n)+\binom{k+1}2}$, together with $\Ness=S\eps^{-2k}2^{\binom{k+1}2}$, $\sum_{t<T}\binom tk=\binom T{k+1}$ and $k(k-1-n)+2\binom{k+1}2=-k(n-2k)$.

\paragraph{Choice of parameters.}
Take $k=\lfloor n/4\rfloor$, which maximizes $k(n-2k)$ up to rounding, and $\eps=2^{-3cn}$. Then $k(n-2k)=n^2/8-O(n)$, and with $S\le2^{\kappa n^2}$, $T\le2^{cn}$ and $\binom T{k+1}\le T^{k+1}$, the last term of~\eqref{eq:final} is at most
\[
 2^{\kappa n^2+cn(k+1)+6cnk-k(n-2k)}=2^{(\kappa-1/8+7c/4)n^2+O(n)} .
\]
For $0<c<\frac47\big(\frac18-\kappa\big)$ this is $2^{-\Omega(n^2)}$. The first two terms are at most $2^{1-3n/4}$ and $2^{-2cn}$. So $p_{\rm succ}\le2^{-cn}$ for all sufficiently large $n$. For $\kappa=1/10$ we have $\frac47(\frac18-\kappa)=\frac1{70}>\frac1{100}$.
\end{proof}

\section{Proof of the forgetting lemma}\label{sec:minimax}

We prove Lemma~\ref{lem:forget}, assuming a counting lemma, Lemma~\ref{lem:count}, which we will prove in Section~\ref{sec:essential}. Let $\{\rho_x\}$ be prepared from at most $k$ equations with distribution $\nu$ and states $\tau_G$, and let $\cC$ be the set of forgotten states~\eqref{eq:forgotten} over all forgetting rules. We have to find $\widehat\rho\in\cC$ close to $\rho$.

\paragraph{Distance as distinguishing.}
Imagine a distinguisher that sees $x$ and the memory and wants to tell whether forgetting took place. For classical memory, a strategy for this distinguisher is a function $Q(x,w)\in[0,1]$, the probability of accepting when the string is $x$ and the memory state is $w$. On the joint distribution $\rho_x(w)$, the probability that the string is $x$ and the memory state is $w$, it accepts with probability $\sum_{x,w}Q(x,w)\,\rho_x(w)$. For quantum memory, the distinguisher applies a measurement to the memory that may depend on $x$, and accepts with probability $\Tr(Q_x\rho_x)$ for a matrix $0\preceq Q_x\preceq\Id$. We call the family $\{Q_x\}$ a \emph{test}. For classical memory $Q_x$ is the diagonal matrix with entries $Q(x,w)$, and in both cases the test accepts with probability $\sum_x\Tr(Q_x\rho_x)$. Half the distance between two states is the largest difference between the probabilities with which a test accepts them:
\begin{equation}\label{eq:dual}
 \tfrac12\sum_x\norm{\rho_x-\rho'_x}_1=\max_Q\sum_x\Tr\big(Q_x(\rho_x-\rho'_x)\big),
\end{equation}
where the maximum is over tests and is attained by the projections onto the positive parts of the matrices $\rho_x-\rho'_x$. The learner's final measurement is a test, with $Q_x=\cM_x$. So is the test that ignores the memory and checks whether $x$ solves a fixed full system, which shows that forgetting cannot always be free. In the example of the introduction, the test that checks whether $x_1+x_2$ equals the memory bit accepts with probability one both before and after forgetting.

\paragraph{The minimax theorem.}
The set $\cC$ is convex, because the constraints on the operators $\sigma_{G,J}$ are preserved by convex combinations, and it is compact. The tests also form a compact convex set, and the difference between the acceptance probabilities of a test on $\rho$ and on $\rho'$ is linear in the test and affine in $\rho'$. Hence
\begin{equation}\label{eq:minimax}
\begin{aligned}
 \min_{\rho'\in\cC}\tfrac12\sum_x\norm{\rho_x-\rho'_x}_1
 &=\min_{\rho'\in\cC}\max_Q\sum_x\Tr\big(Q_x(\rho_x-\rho'_x)\big)\\
 &=\max_Q\min_{\rho'\in\cC}\sum_x\Tr\big(Q_x(\rho_x-\rho'_x)\big).
\end{aligned}
\end{equation}
The first equality is the duality~\eqref{eq:dual}, and the second is the minimax theorem. So it suffices to defeat each test separately, with a forgetting rule chosen after seeing the test. A forgetting rule that attains the minimum on the left of~\eqref{eq:minimax} then works against all tests at once.

\paragraph{The best forgetting against one test.}
Fix a test $\{Q_x\}$. If we forget down to a system $J$, $x$ becomes uniform on $F_J$, and the best we can do against the test is to put the memory in the state that the test accepts most often for this distribution of $x$. For classical memory this is the best memory state for $J$, and the test then accepts with probability
\[
 q_J=\max_w\,\E_{x\sim\mu_J}Q(x,w).
\]
For quantum memory, let $Q_J=\E_{x\sim\mu_J}Q_x$. A memory in the state $\sigma$ is accepted with probability $\Tr(Q_J\sigma)$, and the best state is a top eigenvector of $Q_J$, so
\[
 q_J=\max_\sigma\Tr(Q_J\sigma)=\norm{Q_J} .
\]
For classical memory $Q_J$ is diagonal with entries $\E_{x\sim\mu_J}Q(x,w)$, and the two definitions agree. By~\eqref{eq:prep} and~\eqref{eq:forgotten}, the test accepts $\rho$ and the forgotten state $\widehat\rho$ of a rule with probabilities
\[
 \E_{G\sim\nu}\Tr(Q_G\tau_G)\qquad\text{and}\qquad
 \E_{G\sim\nu}\Big(\ind{\rank G<k}\Tr(Q_G\tau_G)+\ind{\rank G=k}\sum_{J\subsetneq G}\Tr(Q_J\sigma_{G,J})\Big).
\]
Against this one test we use a rule without randomness, which depends on the test. On each full $G$ it keeps a proper subsystem $J^*$ that maximizes $q_J$, and puts the memory in a best state for $J^*$. In terms of Definition~\ref{def:forget}, $\sigma_{G,J^*}$ is the projection onto a unit eigenvector of $Q_{J^*}$ for $q_{J^*}$, and $\sigma_{G,J}=0$ for the other $J$. For classical memory, the rule keeps $J^*$ and sets the memory to its best state. The terms of rank less than $k$ cancel, and $\Tr(Q_G\tau_G)\le q_G$, so
\begin{equation}\label{eq:loss}
 \sum_x\Tr\big(Q_x(\rho_x-\widehat\rho_x)\big)\le\sum_{\rank G=k}\nu(G)\Big(q_G-\max_{J\subsetneq G}q_J\Big).
\end{equation}
The loss on $G$ is large only if the test needs all the equations of $G$, in the following sense.

\begin{definition}[Essential systems]\label{def:essential}
A full system $G$ is \emph{essential} for the test if $q_G>q_J+\eps$ for every proper subsystem $J\subsetneq G$.
\end{definition}

\begin{lemma}[Counting essential systems]\label{lem:count}
For every test, at most $\Ness=S\eps^{-2k}2^{\binom{k+1}{2}}$ full systems are essential, where $S$ is the dimension of the memory.
\end{lemma}

Each term in parentheses in~\eqref{eq:loss} is at most $\eps$ if $G$ is not essential and at most one otherwise. By Lemma~\ref{lem:count},
\[
 \min_{\rho'\in\cC}\sum_x\Tr\big(Q_x(\rho_x-\rho'_x)\big)
 \le\eps+\sum_{G\text{ essential}}\nu(G)\le\eps+\Ness\,p_k(\nu).
\]
With~\eqref{eq:minimax}, this proves~\eqref{eq:forget} and completes the proof of Lemma~\ref{lem:forget}, given Lemma~\ref{lem:count}.

\section{Counting essential systems}\label{sec:essential}

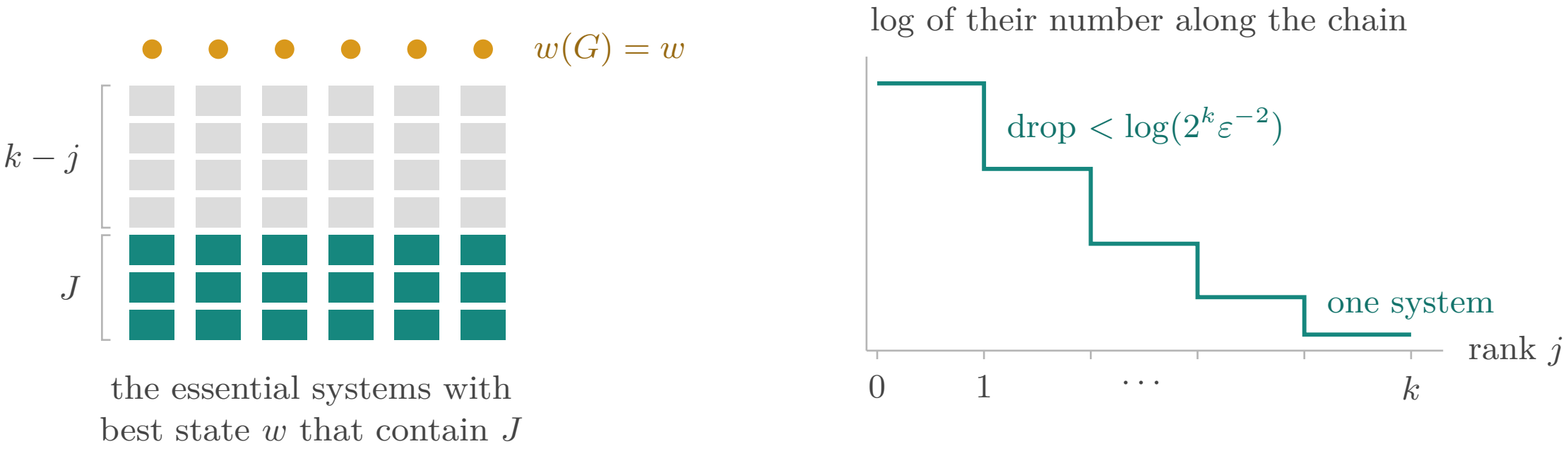
\begin{figure}[ht]
\centering
\begin{tikzpicture}
 \begin{scope}
  \foreach \c in {0,1,2,3,4,5} {
   \foreach \y in {0.4,0.75,1.1} \fill[qteal] (0.62*\c,\y) rectangle (0.62*\c+0.42,\y+0.28);
   \foreach \y in {1.45,1.8,2.15,2.5} \fill[qghost] (0.62*\c,\y) rectangle (0.62*\c+0.42,\y+0.28);
   \fill[qgold] (0.62*\c+0.21,3.12) circle (2.6pt);
  }
  \node[font=\footnotesize,text=qgold!70!black,anchor=west] at (3.65,3.12) {$w(G)=w$};
  \draw[qline,line width=0.5pt] (-0.18,0.4) -- (-0.26,0.4) -- (-0.26,1.38) -- (-0.18,1.38);
  \node[qsub,anchor=east] at (-0.32,0.89) {$J$};
  \draw[qline,line width=0.5pt] (-0.18,1.45) -- (-0.26,1.45) -- (-0.26,2.78) -- (-0.18,2.78);
  \node[qsub,anchor=east] at (-0.32,2.1) {$k-j$};
  \node[qsub,anchor=north,text width=4.2cm] at (1.7,0.2) {the essential systems with best state $w$ that contain $J$};
 \end{scope}
 \begin{scope}[shift={(7.0,0.3)}]
  \draw[qline,line width=0.5pt] (-0.1,0) -- (-0.1,2.75);
  \draw[qline,line width=0.5pt] (-0.1,0) -- (5.3,0);
  \draw[qteal,line width=1.1pt] (0,2.5) -- (1,2.5) -- (1,1.7) -- (2,1.7) -- (2,1.0) -- (3,1.0) -- (3,0.5) -- (4,0.5) -- (4,0.15) -- (5,0.15);
  \foreach \x in {0,1,2,3,4,5} \draw[qline,line width=0.5pt] (\x,0) -- (\x,-0.08);
  \node[qsub,anchor=north] at (0,-0.1) {$0$};
  \node[qsub,anchor=north] at (1,-0.1) {$1$};
  \node[qsub,anchor=north] at (2.5,-0.1) {$\cdots$};
  \node[qsub,anchor=north] at (5,-0.1) {$k$};
  \node[qsub,anchor=west] at (5.4,0) {rank $j$};
  \node[qsub,anchor=south west] at (-0.2,2.8) {$\log$ of their number along the chain};
  \node[font=\footnotesize,text=qteal!85!black,anchor=west] at (1.08,2.1) {drop $<\log(2^{k}\eps^{-2})$};
  \node[font=\footnotesize,text=qteal!85!black,anchor=west] at (4.08,0.42) {one system};
 \end{scope}
\end{tikzpicture}
\caption{Counting essential systems at one memory state $w$, for classical memory. Left: the essential systems that chose $w$ and contain the equations $J$ found so far. Right: by~\eqref{eq:popular}, adding the next equation loses less than a factor $2^{k-j}\eps^{-2}$, and at rank $k$ a single system remains. So at most $\eps^{-2k}2^{\binom{k+1}2}$ essential systems chose $w$.}\label{fig:chain}
\end{figure}

We prove Lemma~\ref{lem:count}. Fix a test $\{Q_x\}$, and let $Q_J$ and $q_J$ be as in Section~\ref{sec:minimax}. The idea is easiest to see for classical memory. There each essential system $G$ has a best memory state $w(G)$, at which $\E_{x\sim\mu_G}Q(x,w)$ attains $q_G$, and we say that $G$ \emph{chose} $w(G)$. Since there are at most $S$ memory states, it suffices to fix a memory state $w$ and show that fewer than $\eps^{-2k}2^{\binom{k+1}2}$ essential systems chose it. We show that some equation is common to many of these systems, that some second equation is common to many of those, and so on. More precisely, among the systems that contain the $j$ equations found so far, more than an $\eps^22^{j-k}$ fraction contain the next one. After $k$ steps the remaining systems have $k$ independent equations in common and therefore coincide. Since the $k$ steps retain more than an $\eps^{2k}2^{-\binom{k+1}2}$ fraction of the systems that chose $w$, there are fewer than $\eps^{-2k}2^{\binom{k+1}2}$ such systems. Figure~\ref{fig:chain} shows the argument. Summing over the at most $S$ memory states $w$ is the only place where the size of the memory enters. For quantum memory the number of systems that chose $w$ is replaced by the operator norm of the sum of the projections onto their best states.

\begin{proof}[Proof of Lemma~\ref{lem:count}]
For each essential $G$ let $|\psi_G\rangle$ be a unit eigenvector of $Q_G$ for its largest eigenvalue $q_G$, and let $\Pi_G=\ketbra{\psi_G}$, so that $\Pi_GQ_G=q_G\Pi_G$. For every system $J$ of rank at most $k$ let
\[
 N_J=\sum_{G\supseteq J\text{ essential}}\Pi_G .
\]
For classical memory we can take $|\psi_G\rangle$ to be the basis vector of $w(G)$, and then $N_J$ is diagonal and its entry at $w$ is the number of essential systems that contain $J$ and chose $w$.

\emph{One more equation.} Let $J$ have rank $j<k$ and $\lambda=\norm{N_J}>0$, and let $v$ be a unit vector with $N_Jv=\lambda v$. We show that some $K\gtrdot J$ satisfies
\begin{equation}\label{eq:popular}
 \norm{N_K}>\eps^2\,2^{j-k}\,\lambda .
\end{equation}
Apply Fact~\ref{fact:parseval} to $\{Q_x\}$ and $J$, and let $D_K=Q_K-Q_J$. By~\eqref{eq:telescope}, $Q_G-Q_J=\sum_{J\lessdot K\subseteq G}D_K$ for every $G\supseteq J$. Expanding $N_K$ and collecting the terms by $G$,
\begin{align*}
 \sum_{K\gtrdot J}\langle v,N_KD_Kv\rangle
 &=\sum_{G\supseteq J\text{ essential}}\langle v,\Pi_G(Q_G-Q_J)v\rangle\\
 &=\sum_{G\supseteq J\text{ essential}}q_G\langle v,\Pi_Gv\rangle-\langle v,N_JQ_Jv\rangle\\
 &>(q_J+\eps)\lambda-\lambda\, q_J=\eps\lambda .
\end{align*}
In the last line, every $G$ in the sum has $q_G>q_J+\eps$ because $J$ is a proper subsystem of $G$, the weights $\langle v,\Pi_Gv\rangle$ are nonnegative and sum to $\langle v,N_Jv\rangle=\lambda$, and $\langle v,N_JQ_Jv\rangle=\lambda\langle v,Q_Jv\rangle\le\lambda q_J$ because $N_Jv=\lambda v$. The individual terms of the first sum need not be real, but the sum is. By the Cauchy--Schwarz inequality and~\eqref{eq:half},
\[
 \eps\lambda<\Big(\sum_{K\gtrdot J}\norm{N_Kv}^2\Big)^{1/2}\Big\langle v,\sum_{K\gtrdot J}D_K^2\,v\Big\rangle^{1/2}
 \le\Big(\sum_{K\gtrdot J}\norm{N_Kv}^2\Big)^{1/2}\big(\tfrac12\big)^{1/2}.
\]
Each essential $G\supseteq J$ contains $2^{k-j}-1$ extensions of $J$, so $\sum_{K\gtrdot J}N_K=(2^{k-j}-1)N_J$. With $N_K^2\preceq\norm{N_K}N_K$ this gives
\[
 \sum_{K\gtrdot J}\norm{N_Kv}^2\le\max_{K\gtrdot J}\norm{N_K}\sum_{K\gtrdot J}\langle v,N_Kv\rangle
 =\max_{K\gtrdot J}\norm{N_K}\,(2^{k-j}-1)\lambda .
\]
Combining the two displays, $2\eps^2\lambda^2<\max_{K\gtrdot J}\norm{N_K}(2^{k-j}-1)\lambda$, which implies~\eqref{eq:popular}.

\emph{The whole system.} If no full system is essential there is nothing to prove. Otherwise $N_\varnothing\ne0$, and applying~\eqref{eq:popular} $k$ times, each time with a new maximizing vector, gives a chain $\varnothing=J_0\lessdot J_1\lessdot\cdots\lessdot J_k$ with $\norm{N_{J_{j+1}}}>\eps^22^{j-k}\norm{N_{J_j}}$. The system $J_k$ is full, so $N_{J_k}$ is either zero or the single projection $\Pi_{J_k}$, and $\norm{N_{J_k}}\le1$. Therefore
\[
\begin{aligned}
 \#\{G\text{ essential}\}
 &=\Tr N_\varnothing\\
 &\le S\,\norm{N_\varnothing}\\
 &\le S\prod_{j=0}^{k-1}\frac{2^{k-j}}{\eps^2}\,\norm{N_{J_k}}\\
 &\le S\eps^{-2k}2^{\binom{k+1}{2}}.
\end{aligned}
\]
The equality holds because each $\Pi_G$ has trace one, and the first inequality because $N_\varnothing\succeq0$ acts on a space of dimension at most $S$. The second inequality applies the chain, and the last uses $\norm{N_{J_k}}\le1$ and $\prod_{j=0}^{k-1}2^{k-j}=2^{\binom{k+1}2}$. This proves the lemma.
\end{proof}

\begin{remark}
The example of the introduction shows why the proof sums over all extensions of $J$ inside $G$, and not only over those spanned by the original equations. There $J=\varnothing$, and for the test that checks whether $x_1+x_2=w$, the extensions $x_1=b_1$ and $x_2=b_2$ have $D_K=0$, while their sum has $D_K=\frac12$ at the memory state $w=b_1+b_2$. This single extension carries the entire gain $q_G-q_\varnothing$.
\end{remark}

\section{Reaching a fixed system}\label{sec:reach}

We prove Lemma~\ref{lem:reach} by induction on the number of samples. By the definition of the simulated process and Fact~\ref{fact:prep}, a system $G_t\sim\nu_t$ arises from $G_{t-1}\sim\nu_{t-1}$ as follows. A subsystem $J\subseteq G_{t-1}$ of rank less than $k$ is chosen, with $J=G_{t-1}$ if $G_{t-1}$ is not full, then a uniform mask $a$ is drawn independently of $G_{t-1}$ and $J$, and $\bar G_t=\bar J+\langle a\rangle$. Only the masks matter for the lemma.

For $0\le j\le k$ let
\[
 \beta_{t,j}=\max_{\substack{M\subseteq \F^n\\\dim M=j}}\Pr_{G\sim\nu_t}[M\subseteq\bar G].
\]
Then $\beta_{t,0}=1$, and $\beta_{0,j}=0$ for $j>0$ because $\nu_0$ is the point mass at the empty system. Also $p_k(\nu_t)\le\beta_{t,k}$, since a full system $G$ is determined by $\bar G$ and its labels.

Fix $M$ of dimension $j>0$, and for each hyperplane $H$ of $M$ fix a vector $v_H\in M\setminus H$. Suppose that $M\subseteq\bar G_t=\bar J+\langle a\rangle$. If $M\subseteq\bar J$, then $M\subseteq\bar G_{t-1}$. Otherwise $H=M\cap\bar J$ is a hyperplane of $M$, because $M\subseteq\bar J+\langle a\rangle$, and $H\subseteq\bar J\subseteq\bar G_{t-1}$. The vector $v_H$ lies in $\bar J+\langle a\rangle$ but not in $\bar J$, so $a\in v_H+\bar J$. Since $J$ is chosen before $a$ is drawn and $|\bar J|\le2^{k-1}$, this last event has probability at most $2^{k-1-n}$ given $G_{t-1}$ and $J$. A union bound over the $2^j-1$ hyperplanes of $M$ gives
\[
 \Pr[M\subseteq\bar G_t]\le\Pr[M\subseteq\bar G_{t-1}]+2^{k-1-n}\sum_H\Pr[H\subseteq\bar G_{t-1}],
\]
and taking the maximum over $M$,
\begin{equation}\label{eq:recurrence}
 \beta_{t,j}\le \beta_{t-1,j}+(2^j-1)\,2^{k-1-n}\,\beta_{t-1,j-1}.
\end{equation}

We prove~\eqref{eq:reach}, that is,
\[
 \beta_{t,j}\le\binom tj\,2^{j(k-1-n)+\binom{j+1}2}\qquad\text{for all }0\le j\le k,
\]
by induction on $t$. For $t=0$ it holds because $\beta_{0,0}=1$ and $\beta_{0,j}=0$ for $j>0$, and for $j=0$ it holds because $\beta_{t,0}=1$. Let $t\ge1$ and $j\ge1$, and assume the bound for $t-1$ and all $j$. Then
\[
\begin{aligned}
 \beta_{t,j}
 &\le\beta_{t-1,j}+(2^j-1)\,2^{k-1-n}\,\beta_{t-1,j-1}\\
 &\le\binom{t-1}j2^{j(k-1-n)+\binom{j+1}2}+2^j\cdot2^{k-1-n}\binom{t-1}{j-1}2^{(j-1)(k-1-n)+\binom j2}\\
 &=\left[\binom{t-1}j+\binom{t-1}{j-1}\right]2^{j(k-1-n)+\binom{j+1}2}\\
 &=\binom tj\,2^{j(k-1-n)+\binom{j+1}2}.
\end{aligned}
\]
The first line is~\eqref{eq:recurrence}. The second line applies the induction hypothesis to $\beta_{t-1,j}$ and to $\beta_{t-1,j-1}$, and uses $2^j-1\le2^j$. The third line uses $j+\binom j2=\binom{j+1}2$, and the last is Pascal's identity $\binom{t-1}j+\binom{t-1}{j-1}=\binom tj$. With $p_k(\nu_t)\le\beta_{t,k}$, this proves Lemma~\ref{lem:reach}.

\paragraph{AI disclosure.}
We have worked on this problem since 2020, at first following Raz's approach based on a potential function. Starting with GPT~5.2, we used AI systems to help build a proof, and GPT~6.3 found a first proof. We then tried several proof strategies, again with the help of these systems, simplified the argument, and arrived at the proof presented here, which we find the most intuitive and elementary. Claude Opus~5.5 and GPT~6.3 helped with the editorial work and with the literature search. We have audited the proofs. Claude also wrote a formalization of the proof in Lean~4 with Mathlib, which is available at \url{https://github.com/archeart/parity-learning-lean}.

\bibliographystyle{alpha}
\bibliography{references}

\end{document}